\documentclass[10pt,conference]{IEEEtran}

\usepackage{cite}
\usepackage{booktabs}
\usepackage{amsmath,amssymb,amsfonts}
\usepackage{algorithmic}
\usepackage{graphicx}
\usepackage{textcomp}
\usepackage{xcolor}
\usepackage{enumitem}
\usepackage{array}
\usepackage{tabularx}
\usepackage{hyperref}
\hypersetup{hidelinks}
\usepackage{dblfloatfix}
\usepackage{placeins}
\usepackage{pgfplots}
\pgfplotsset{compat=1.18}
\usepgfplotslibrary{statistics}
\usetikzlibrary{positioning,calc}

\definecolor{themeblue}{RGB}{42,123,181}
\definecolor{themebluefill}{RGB}{96,167,214}

\providecommand{\Description}[1]{}

\def\BibTeX{{\rm B\kern-.05em{\sc i\kern-.025em b}\kern-.08em
    T\kern-.1667em\lower.7ex\hbox{E}\kern-.125emX}}

\begin{document}
\title{
Characterizing Human-Agent Dynamics  \\in Agent-authored Pull Requests
}
\author{
  \IEEEauthorblockN{Ziyou Li, Razvan Mihai Popescu, Maliheh Izadi}
  \IEEEauthorblockA{Delft University of Technology, The Netherlands\\
  Ziyou.Li@tudelft.nl, R.M.Popescu@tudelft.nl, M.Izadi@tudelft.nl}
}
\maketitle

\begin{abstract}
Pull requests (PRs) are becoming the primary interface through which coding agents contribute to software repositories, yet how these contributions are reviewed remains poorly understood.
Existing evaluations largely reduce agent-authored  PRs to a single endpoint (e.g., merged or closed). This collapses fundamentally different review histories into the same label: a PR integrated without any visible feedback looks identical to one that went through several rounds of feedback and revision. We argue that agent-authored PRs must instead be studied as workflows. To this end, we reconstruct four stages, namely \textit{Entry}, \textit{Feedback}, \textit{Feedback-response Cycles}, and \textit{Integration}, from public GitHub timelines across a same-window corpus of 325,523 agent-authored  PRs,
linked to comments, reviews, commits, actor metadata, and outcomes.
Only 10.5\% of agent-authored PRs receive review-relevant feedback under our main filter (26.6\% receive any comment or review), and among these, the first such feedback is nearly as likely to come from an agent (47.4\%) as from a human (50.0\%), so first-line triage is itself partly automated. Most PRs follow one of two low-interaction pathways, no visible feedback (73.4\%) or feedback without a code response (13.6\%), while cycle-bearing PRs show larger post-feedback revisions. Late-feedback PRs, whose final feedback follows the last code change and is often approval-like, merge most often. Still, this pathway also includes PRs with earlier revision cycles, so approval and merge labels alone do not reveal how much iteration occurred. Merge rate and review presence are therefore incomplete proxies for how agent-authored contributions are handled, and PR-thread workflow signals should be reported alongside acceptance when evaluating coding agents. We publicly share our code and data for future research.
\end{abstract}

\begin{IEEEkeywords}
AI Agents, Pull Requests, Code Review, HCI
\end{IEEEkeywords}

\section{Introduction}

Coding agents are moving from local completion and chat assistance toward repository-facing tools that can plan tasks, edit multiple files, run checks, and open pull requests (PRs) on GitHub~\cite{liRiseAITeammates2025a,treudeHowDevelopersInteract2025,chenCodeMeMe2025}.
This shift relocates where agent work becomes accountable because a patch produced by an agent is not project state until it passes through the repository's PR workflow.
The PR thread is therefore the gate at which human developers and an agent's output actually meet.

Yet we still evaluate that output almost entirely by its endpoint.
Coding-agent benchmarks and recent studies of agent-authored PRs report task completion, benchmark accuracy, code change, testing, security, reviewer engagement, review loops, acceptance, and merge rates~\cite{wangSurveyLargeLanguage2024,liangSWEBenchIllusionWhen2025a,watanabeUseAgenticCoding2026,watanabeHowAICoding2026,popescu2026autonomous,ogenrwotHowAICoding2026,haqueAutonomousAgentsContribute2026,siddiqSecurityAgeAI2026,yoshiokaLetsMakeEvery2026,nachumaWhenAITeammates2026,gaoAutopilotEmpiricalStudy2026}.
These measures matter, but a merge label collapses everything happening between PR creation and integration.
The same ``merged'' outcome can describe a PR that was integrated with no visible feedback, one with a short exchange followed by a fix, or one with several rounds of revision.
These cases are identical as outcomes, but not as process.

Opening the thread, however, is not straightforward.
PRs are socio-technical workflows shaped by technical risk, contributor history, project norms, and reviewer workload~\cite{tsayInfluenceSocialTechnical2014,kononenkoStudyingPullRequest2018,yuWaitItDeterminants2015}, and agent-authored PRs add new measurement hazards.
Feedback may originate from humans, agents, or automation bots, and raw PR-thread messages may mix review-relevant feedback with deployment, status, helper, or check boilerplate.
Characterizing how agent PRs are handled therefore requires reconstructing the PR timeline as layered evidence rather than merely counting whether a PR was reviewed or merged.

We take this view and study agent-authored PRs as feedback-response-revision-integration workflows.
From public PR timelines, we distinguish raw visible feedback from retained review-relevant feedback, identify who first engages, summarize feedback body form and intent, reconstruct feedback-response cycles, and relate the resulting workflow pathways to integration endpoints.
Our contribution is a PR-level reconstruction of how entry, feedback, actors, post-feedback code activity, and endpoint compose in one public workflow, showing where GitHub-visible interaction is recorded or absent.
While capturing visible activity rather than subjective intent, these traces offer a measurable view of the visible side of collaboration and hint at the socio-technical burden on human maintainers.\space{}

We assemble a large-scale corpus of 325,523 agent-authored PRs from public GitHub repositories.
We link each PR to its comments, reviews, commits, actor metadata, and outcomes.
Four research questions (RQ) drive our analysis.
\begin{itemize}
    \item \textbf{RQ1 (Entry).} \textit{How often} do agent-authored PRs enter PR-thread interaction, and \textit{who} enters first?
    \item \textbf{RQ2 (Feedback).} \textit{Where} is feedback delivered, \textit{who} provides it, and what \textit{body forms} and \textit{intents} appear?
    \item \textbf{RQ3 (Feedback-response cycles).} What \textit{workflow pathways}, \textit{cycle latencies}, and \textit{code activity} follow feedback?
    \item \textbf{RQ4 (Integration).} How do entry, feedback, and response cycles compose with \textit{integration outcomes}?
\end{itemize}

Our results show that agent-authored PRs follow no single review path, and the endpoint hides most of it. The majority of agent PRs receive no visible feedback, and when feedback does occur, first-line triage is nearly evenly split between humans and agents, revealing a partly automated feedback loop. Post-feedback revision is sparse overall, concentrated mostly in a heavy tail of cycle-bearing PRs. Late-feedback PRs (where final feedback follows the last code change) merge most often, yet because this pathway also includes PRs with earlier cycles, approval and merge labels alone fail to show how much iteration occurred.

These findings argue that coding-agent evaluation should report PR-thread workflow signals, including feedback entry, retained feedback, first retained actor, feedback body form, feedback intent, response timing, post-feedback revision, and integration endpoint, instead of reducing them to pass, review, or merge labels.
Our contributions are as follows.
\begin{enumerate}
    \item \textbf{In-the-wild PR workflow corpus.}
    We construct and open-source a comprehensive dataset of over 325,000 agent-authored PRs (with human and bot baselines), linking PR-thread comments, feedback bodies, actor metadata, and integration outcomes.
    We publicly release our analysis code, generated tables and figures, and source maps for reported numbers alongside the full dataset~\cite{anonymous_authors_2026_23834772}.
    \item \textbf{Human-agent PR workflow framework.}
    We conceptualize agent-authored PRs through a four-stage process (Entry, Feedback, Feedback-Response Cycle, and Integration). This framework provides standardized measures, such as cycle timing and intent, to evaluate PRs as interactive workflows rather than static endpoints.
    \item \textbf{Empirical characterization of agent-authored PR workflows.}
    We provide a large-scale characterization of agent-driven workflows, revealing that first-line triage is often automated (47.4\% agent-driven) and that visible human-agent interaction seldom focuses on code correctness. We show that the vast majority of agent PRs show no visible feedback-response cycle, exposing the limits of using merge rates as a proxy for successful collaboration.
\end{enumerate}

\section{Methodology}
\label{methodology}

\begin{table*}[!t]
\caption{Repository-visible signals and unique collected dataset size before scoped baseline filtering.}
\label{tab:dataset_overview}
\centering
\resizebox{\textwidth}{!}{\begin{tabular}{>{\raggedright\arraybackslash}p{0.14\textwidth} >{\raggedright\arraybackslash}p{0.30\textwidth} >{\centering\arraybackslash}p{0.06\textwidth} >{\centering\arraybackslash}p{0.10\textwidth} >{\centering\arraybackslash}p{0.10\textwidth} >{\centering\arraybackslash}p{0.08\textwidth} >{\centering\arraybackslash}p{0.07\textwidth}}
\toprule
\textbf{Author} & \textbf{Repository-visible signal} & \textbf{Unique PRs} & \textbf{Base repos} & \textbf{Commits} & \textbf{Comments} & \textbf{Reviews} \\
\midrule
Google Jules & author:google-labs-jules[bot] & 64,547 & 17,203 & 67,468 & 29,025 & 7,582 \\
Cursor & head:cursor/ & 54,039 & 20,373 & 76,233 & 28,882 & 5,644 \\
Devin & author:devin-ai-integration[bot] & 49,305 & 7,092 & 99,741 & 56,576 & 13,029 \\
OpenAI Codex & head:codex/ & 48,471 & 18,070 & 47,021 & 6,812 & 3,997 \\
Claude Code & ``Co-Authored-By: Claude''; ``Generated with Claude Code'' & 46,772 & 14,832 & 131,415 & 35,941 & 20,674 \\
GitHub Copilot & head:copilot/ & 44,886 & 20,153 & 108,167 & 42,226 & 31,672 \\
JetBrains Junie & author:{jetbrains-junie,junie-eap}[bot]& 10,472 & 9,596 & 17,018 & 1,345 & 270 \\
Codegen & ``About Codegen'' & 8,651 & 2,356 & 17,343 & 17,088 & 3,025 \\
Cosine & head:cosine/ & 4,373 & 904 & 12,348 & 1,521 & 685 \\
Amazon Q Developer & author:amazon-q-developer[bot] & 2,129 & 684 & 2,534 & 7,308 & 10,385 \\
OpenHands & head:openhands; \{''Co-authored-by: '', ''Automatic fix generated by''\} ''OpenHands'' & 1,797 & 340 & 6,529 & 3,423 & 1,556 \\
Tembo & head:tembo/ & 1,024 & 197 & 1,629 & 903 & 144 \\
Human & Same-window human baseline & 31,443 & 22,538 & 95,424 & 18,559 & 21,401 \\
\midrule
\textbf{Total} &  & \textbf{367,868} & \textbf{129,993} & \textbf{682,324} & \textbf{249,539} & \textbf{120,042} \\
\bottomrule
\end{tabular}}
\end{table*}

\begin{table}[t]
\centering
\caption{Scoped PR analysis groups by author class.}
\label{tab:analysis_data_and_users}
\begin{tabular*}{\columnwidth}{@{\extracolsep{\fill}}lrrr}
\toprule
\textbf{Author} & \textbf{PRs} & \textbf{Merged} & \textbf{Raw PR-thread entry} \\
\midrule
Agent & 325,523 & 224,269 & 86,504 \\
Human & 29,808 & 21,553 & 9,989 \\
Bot & 1,206 & 882 & 509 \\
\bottomrule
\end{tabular*}
\end{table}

\subsection{Data Collection \& Structure}

To collect the data, we follow a scraping procedure similar to prior work~\cite{popescu2026autonomous }.
Our study window is 2025-04-01 to 2026-01-31. We use GitHub  GraphQL to collect PR-level actions and linked metadata for agent-, human-, and bot-authored  PRs.
In this paper, \emph{agent-authored} refers to PRs attributed by visible public signals in Table~\ref{tab:dataset_overview}~\cite{popescu2026autonomous, watanabeUseAgenticCoding2026, watanabeHowAICoding2026 }.
When multiple signals match, account- and branch-based signals take precedence over text matches.
The unit of analysis is, hence, the PR timeline reconstructed from PR actions.

Feedback-actor classes are assigned using GitHub account signals.
\emph{Human} denotes an account with no remaining agent or automation-bot signal after refinement.
\emph{Agent} denotes an account whose normalized login matches coding-agent or review-agent patterns.
\emph{Automation bot} denotes an account whose login matches explicit bot markers or service-automation patterns, including dependency, CI, coverage, quality, deployment, CLA, and merge-queue services.
This label does not require GitHub's account type to be \texttt{Bot}, as bot accounts may also be running under regular user accounts~\cite{duma2026reviews}.
Figures abbreviate these classes as Human, Agent, and Bot.

Table~\ref{tab:dataset_overview} summarizes the collected dataset by tracking group and the repository-visible signals used for attribution.
In the table, PR counts use distinct canonical repository–PR keys, repository counts use distinct base repositories, and commit, comment, and review counts use distinct GitHub event identifiers.
Because a PR can match multiple agent signals, the agent rows might overlap, hence the total row reports the unique union across groups.\space{}
\space{}Table~\ref{tab:analysis_data_and_users} summarizes the author groups retained for analysis.
For footprint analyses, public metadata are also collected for 58,262 accounts that engage with agent-authored PRs.
Among these accounts, 56,190 have non-zero public contribution volume, with a median account tenure of 5.35 years (IQR 1.99–10.14).\space{}

\subsection{Analysis subsets}
\label{sec:analysis_subsets}

\space{}After deduplication, the analysis corpus contains 325,523 agent-authored PRs, 29,808 human-authored PRs, and 1,206 bot-authored PRs.
All measures are derived from reconstructed public PR timelines, with units of analysis defined for each research question.
RQ1 and RQ4 use PR-level denominators for entry and integration outcomes.
RQ2 uses feedback-event and feedback-body denominators.
RQ3 uses PR-level denominators for pathways and cycle-level denominators for latency and response measures.
PRs without feedback remain in the pathway and integration analyses.
Measures of feedback content, code response, and endpoint timing use the eligible subsets corresponding to their respective events.\space{}
\subsection{PR Timeline Construction}
\label{sec:method_timeline}

\begin{figure*}[t]
  \centering
  \includegraphics[width=\textwidth]{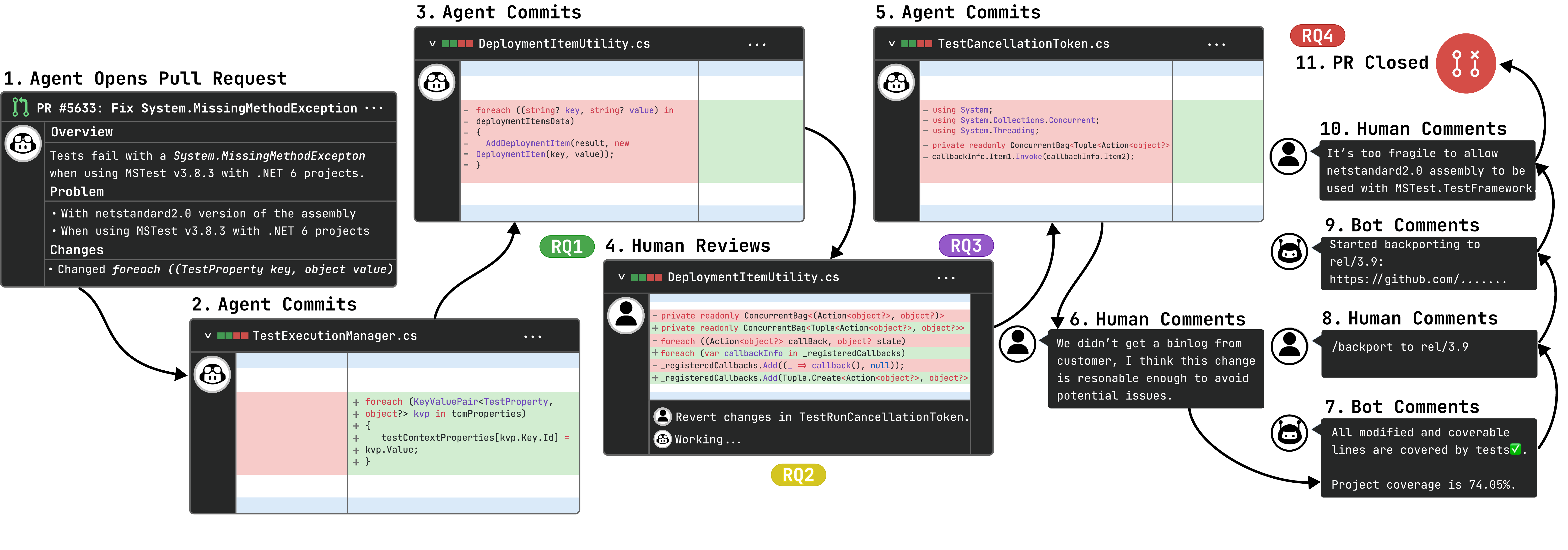}
  \caption{Timeline of agent-authored PR microsoft/testfx\#5633, with events numbered in order. Tags mark where each RQ applies: a human review is the first entry (RQ1) and asks for a revert (RQ2), the agent's next commit completes a feedback-response cycle (RQ3), and the PR is closed without merge (RQ4). Its final feedback (6--10) follows its last commit (5), placing it in the late-feedback pathway.}
  \Description{Two-part figure.
  The upper panel shows an agent-authored pull request moving from open and entry through feedback and response states to an endpoint, with RQ1 through RQ4 mapped to the stages.
  The lower panel shows an example pull request timeline with open, commits, reviews, comments, response commits, and closure.}
  \label{fig:method_rq_workflow_timeline}
\end{figure*}

For each PR, we reconstruct an ordered public timeline by merging \texttt{Open}, \texttt{Comment}, \texttt{Review}, and \texttt{Commit} actions with normalized actor logins and UTC timestamps.
The first \texttt{Open} action defines the opening time and normalized PR-author login.
The resulting timeline is the ordered action sequence used throughout the paper.
\space{}The first entry event is the earliest \texttt{Comment} or \texttt{Review} action from an account other than the PR author, with a timestamp strictly later than PR opening.
\texttt{Commit} actions are treated separately as response-eligible code activity in RQ3.
When candidate entry events share the earliest timestamp, \texttt{Comment} takes precedence over \texttt{Review}.\space{}
\space{}The same entry definition is applied to agent-, human-, and bot-authored PRs in the baseline comparison.
PRs without an eligible entry event remain in the full PR corpus for pathway analyses but are excluded from first-entry actor measures.\space{}
Figure~\ref{fig:method_rq_workflow_timeline} illustrates this timeline representation with a representative PR.

\subsection{Baseline construction }

Baseline sets are constructed from the same study window as the agent PR corpus (2025-04-01 to 2026-01-31) and processed with the same  canonicalization pipeline. For all author groups, each PR is mapped to a canonical key of the form  \texttt{repo\_full\_name} \texttt{pr\_number}. When GraphQL pull-request identifiers are available, they are first aligned to this canonical key so that PR rows and PR-action rows can be joined consistently across source tables. After time-window filtering, duplicate PR rows are removed  by canonical PR key, keeping the earliest open action for each PR.

The human baseline is drawn from the companion human PR corpus and is used only for cross-group comparison. The bot baseline is defined coarsely from normalized author logins that match common bot patterns, including explicit  \texttt{[bot]} markers and dependency-update accounts such as  Dependabot and Renovate. In this design, bot-authored  PRs are grouped into a single bot baseline for cross-group comparison.

Agent-, human-, and bot-authored PRs share the same study window, PR-key construction, date filtering, and deduplication pipeline.
This common processing provides a consistent basis for same-window comparisons across PR author groups.

\subsection{Human-Agent PR Workflow Model}
\label{sec:method_workflow_model}

Prior work studies modern code review, PR mining, automation in PR threads, and agent-authored PRs through signals such as reviews, code changes, latency, and merge outcomes.
We connect these signals in one PR trajectory and use it to organize the four RQs and the measures below.

We model each PR as a Human-Agent PR workflow with four stages.
They are \emph{Entry}, \emph{Feedback}, \emph{Feedback-response Cycle}, and \emph{Integration}.
The stages are grounded in GitHub PR events.
Entry begins with the PR \texttt{Open} event and tracks whether a later non-author PR-thread entry appears and who first triages the PR.
Feedback uses PR \texttt{Comment} and \texttt{Review} events from humans, agents, or automation bots, and is characterized by actor, body form, and feedback intent.
Feedback-response Cycle links feedback blocks to later response-eligible \texttt{Commit} events, measuring response timing, response actors, and code-change magnitude.
Integration uses merge and close metadata to classify the PR as merged, closed without merge, or still open at data collection.

Figure~\ref{fig:method_rq_workflow_timeline} marks where each RQ applies in an example PR.

\subsection{Taxonomy Construction}
\label{sec:method_taxonomy_construction}

\subsubsection*{RQ1. Entry}
\label{sec:method_rq1_entry}

To characterize how collaboration begins, we extract entry events from PR timelines.
For each PR, raw entry is the earliest non-author PR-thread comment or review after opening.
Retained entry applies the feedback filter described below before selecting the first retained event.
Commits are not treated as entry feedback and are reserved for code-response analyses.
The resulting measures distinguish visible entry, retained entry, and the source of the first retained feedback.

\paragraph*{Engaging developers and coverage}
An engaging developer is defined as any account that performs at least one human PR action in an agent-authored PR during the study window, for example, commenting, reviewing, committing, or creating an issue.
Accounts identified as non-human automation (bots) or coding agents are excluded using the tracking signals in Table~\ref{tab:dataset_overview}.
The packaged user table contains 58,262 accounts with account-creation timestamps and contribution summaries of the past year preceding data collection, of which 56,190 have nonzero public contribution volume.
For first-human-triager footprint analyses, we join PR-thread accounts to this public-profile table and report unmatched accounts as no-metadata.

\paragraph*{Public GitHub footprint score}
Following large-scale GitHub profiling work~\cite{baoLargeScaleStudy2021}, we construct an empirical public GitHub footprint score for matched first human responders from two public profile signals, account tenure and cumulative public contribution volume.
For each user $u$, $\mathrm{tenure}(u)$ is the number of days between \texttt{created\_at} and a fixed reference time, and $\mathrm{contrib}(u)=\#\mathrm{commits}(u)+\#\mathrm{PRs}(u)+\#\mathrm{reviews}(u)+\#\mathrm{issues}(u)$.
We apply $\log(1+x)$ to both components, winsorize each transformed component at the 5th and 95th percentiles, and min--max normalize to $[0,1]$.
The main specification is an equal-weight score $\mathrm{footprint}(u)=0.5\,\widehat{\mathrm{tenure}}(u)+0.5\,\widehat{\mathrm{contrib}}(u)$.
We convert the continuous score into empirical foorprint quartiles Q1-4 within the covered user subset. Quartiles group accounts by their visible public GitHub activity.
For footprint-stratified PR-level analyses, each PR receives the stratum of its first matched non-author human responder.
PRs without a matched responder remain unlabeled and are excluded from these summaries.

\subsubsection*{RQ2. Feedback}
\label{sec:method_rq2_feedback}

RQ2 characterizes the feedback that appears after an agent-authored PR enters the PR thread.
Feedback events consist of non-author PR-thread comments and reviews after PR opening.
Each event retains its event type, actor, timestamp, and available text body.
We report comments and reviews separately where useful because short comments, formal review bodies, and generated review reports can carry different kinds of feedback.

\paragraph*{Feedback actors}
Each feedback event receives the refined actor class defined above.
Accounts marked by the coarse detector but not safely separable by the refined rules remain \emph{unresolved agent/bot}.
Missing or unrecognized actors remain \emph{unknown}.
Unlike RQ1, which focuses on the first retained triager per PR, RQ2 summarizes all eligible feedback events.
When the feedback actor is a matched human, we attach the public-footprint stratum defined in RQ1.

\paragraph*{Syntax features}
Following work on code-review usefulness, review-comment classification, and review automation~\cite{rahmanPredictingUsefulnessCode2017,liAutomaticClassificationReview2017,goldmanWhatTypesCode2025,wesselDontDisturbMe2021,wesselEffectsAdoptingCode2020,wesselQualityGatekeepersInvestigating2022}, we extract deterministic body-form features from each available feedback body before assigning intent labels.
These features capture body length, code grounding through fenced or inline code markers, structured packaging through Markdown bullets, numbered lists, tables, or summary-like sections, and boilerplate/status markers for CI, deployment, routing, helper, or administrative messages.

\paragraph*{Intent taxonomy}
We construct an intent taxonomy for PR-thread feedback following the human-in-the-loop LLM taxonomy workflow~\cite{shahUsingLargeLanguage2023}, which uses an initial taxonomy, LLM-assisted labeling, human validation, and full-corpus application.
Our initial taxonomy is seeded from prior work on modern code review and review-comment classification.
Code review is known to support defect finding, maintainability discussion, knowledge transfer, and integration decisions~\cite{bacchelliExpectationsOutcomesChallenges2013,sadowskiModernCodeReview2018,mcintoshEmpiricalStudyImpact2016}.
PR reviews and comments have also been classified by correctness, management, interaction, and other review functions~\cite{liAutomaticClassificationReview2017}.
Recent work on useful or LLM-generated code-review comments motivates distinguishing actionable concerns from non-actionable or generated feedback~\cite{rahmanPredictingUsefulnessCode2017,goldmanWhatTypesCode2025}.
Based on these sources and pilot inspection of our feedback bodies, we define seven primary intent labels for aggregate feedback summaries.
They are \textit{Functional}, \textit{Maintainability}, \textit{Documentation}, \textit{Discussion}, \textit{Process}, \textit{Validation}, and \textit{Non-actionable}.
\textit{Maintainability} covers refactoring and cleanup requests, \textit{Process} covers integration, CI, merge, and workflow coordination, and \textit{Validation} covers evidence, reproduction, test, or verification requests.
Figures abbreviate labels only for space, such as \textit{Maint.}, \textit{Docs}, and \textit{Non-action}.

\paragraph*{Intent labeling}
We use the codebook for LLM-assisted labeling.
Two human annotators independently labeled 282 randomly sampled feedback events using the same primary-label taxonomy.
After applying the edited disagreement table, 208 events had matching primary intent labels, yielding Cohen's $\kappa=0.683$, which indicates substantial agreement~\cite{cohenCoefficientAgreementNominal1960}.
The remaining disagreements are excluded from the consensus-gold evaluation.
For the full-corpus labeling, we use the selected scalable setup of \texttt{openai/gpt-4o-mini} with batch size 20 and two examples per label.
These labels are used only as an aggregate descriptive layer: they summarize what retained feedback appears to ask for, but they do not define entry, cycle, pathway, revision, or integration measures.
The primary workflow claims rely on event type, actor class, timestamps, commits, and endpoint metadata.
Given the small held-out set, intent-stratified contrasts should be read as descriptive patterns rather than standalone evidence about feedback quality or causal effects.
We apply this setup to the remaining eligible feedback events.

\subsubsection*{RQ3. Feedback-Response Cycles}
\label{sec:method_rq3_cycles}

RQ3 asks whether commits follow feedback, how many cycles occur, how long they take, and how much code changes.

\paragraph*{Blocks and cycles}
A \emph{feedback block} is a contiguous run of feedback events.
A new block begins after an intervening commit.
A \emph{response block} is the set of commits after a feedback block and before the next feedback block.
A \emph{feedback-response cycle} exists when a feedback block has at least one following commit in its response block.
If no later commit appears, the block is feedback without a code response. Cycles capture temporal order only, not whether a commit addresses the feedback.
Response-eligible commits occur after the PR is opened and before the PR is merged or closed.
We exclude routine merge artifacts, merge-button or merge-queue boundary commits, and commits at or after terminal merge/close.
Events are sorted by timestamp, event priority, and event ID.
At identical timestamps, feedback is ordered before commits, so same-time feedback followed by a commit can be counted as a zero-latency response.

\paragraph*{Pathway taxonomy}
Each scoped PR receives one feedback-response pathway.
The pathway taxonomy is derived exclusively from the reconstructed PR timeline dataset.
The rules are mutually exclusive and exhaustive for scoped PR timelines.
Each PR has no visible feedback, feedback without a later code response, one response cycle, multiple response cycles, or late feedback after the final code change.

\begin{itemize}[leftmargin=1.3em, itemsep=0.15em, topsep=0.2em]
\item \textit{No visible feedback}. No feedback block appears.
\item \textit{Feedback without code response}. Feedback exists, but no later response-eligible commit follows.
\item \textit{Single-feedback response cycle}. Exactly one feedback block is followed by a response block.
\item \textit{Multi-feedback response cycle}. Two or more feedback blocks are followed by response blocks.
\item \textit{Late feedback after final code change}. The final feedback block starts after the final response block.
\end{itemize}

The late-feedback category takes precedence over the single- or multi-cycle count because it describes the PR's final state.
A PR in this category may still have earlier cycles.

\paragraph*{Cycle timing and code response}
Cycle latency is the time from the end of a feedback block to the first commit in its response block.
Latency summaries use only cycles with a response commit.
Cycle times are skewed, so we report medians, IQRs, and upper percentiles.
We measure code-response size at two levels.
At the cycle level, we count response commits, changed lines, changed files, and changed lines per feedback event for each response block.
At the PR level, we split response-eligible commits into pre-feedback and post-feedback commits using the first feedback event.
PRs without visible feedback, or without later response commits, remain in the PR-level denominator with zero post-feedback code response.
We measure changed lines as additions plus deletions when both are available.
Changed files come directly from GitHub's per-commit \texttt{changed\_files}.
For response blocks, we retain the committer GitHub accounts and other activities following feedback.

\subsubsection*{RQ4: Integration}
\label{sec:method_taxonomy_rq4}

RQ4 asks how the PR workflows characterized in the earlier stages are associated with repository endpoints.
Each PR receives one endpoint label: \emph{merged} when a merge timestamp is present, \emph{closed without merge} when a close timestamp appears without a merge timestamp, and \emph{open} when no close timestamp appears by the end of data collection.
When merge and close metadata are both present, we classify the PR as merged because merged PRs are also closed by GitHub workflow.
We keep the full PR-level denominator, so PRs without visible feedback still receive endpoint labels.
The primary stratification is the RQ3 feedback-response pathway, which summarizes whether feedback appeared, whether code activity followed, and whether final feedback was close- or merge-adjacent.
Feedback-to-endpoint timing is computed only when first feedback strictly precedes merge or close; other PRs remain in endpoint denominators but are excluded from latency summaries.
Open or without-close PRs are right-censored by the data-collection window and are interpreted as extraction-time states rather than final states.
Endpoint contrasts use percentage point (pp) differences from the specified baseline.
For construct-specific panels, the baseline is the endpoint rate over the construct's covered PR subset before splitting by that construct.
The covered subsets are first-retained-actor PRs for actor rows, first-retained-intent or body-form PRs for intent/body rows, and scoreable first-human-triager PRs for footprint rows.
Reported deltas are stratified endpoint rates minus the construct baseline.
No regression adjustment is implied.

\begin{figure}[tbp]
  \centering
  \includegraphics[width=0.90\columnwidth]{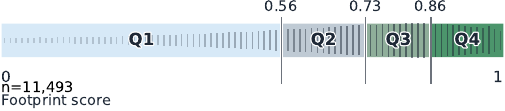}
  \vspace{0.12em}
  \includegraphics[width=0.90\columnwidth]{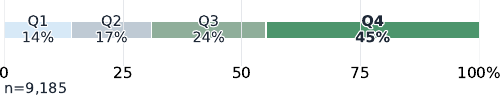}
  \caption{Human footprint score quartiles and scoreable first-human triagers.}
  \Description{Two vertically stacked plots.
  The score-distribution plot is a quartile strip of equal-weight account footprint scores from zero to one with density marks and quartile cut points near 0.56, 0.73, and 0.86.
  The first-retained-human-triager plot is a single stacked percentage bar for scoreable first retained human triagers, ordered from Q1 on the left to Q4 on the right.}
  \label{fig:rq1_human_footprint}
\end{figure}

\subsection{Validation and Robustness}
\label{sec:method_validation}

\paragraph*{Retained-feedback sensitivity}
We evaluate four feedback boundaries.
\emph{Raw visible feedback} includes all post-open non-author PR comments and reviews.
\emph{Relaxed retained feedback} removes only empty-body events and comments or reviews from known status, deployment, CI, helper, routing, release, security-scan, and administrative service accounts.
\emph{Main retained feedback} further excludes deployment previews, CI/check/build summaries, helper invitations, routing or assignment commands, generated summary shells without review findings, release/version notices, CLA/administrative messages, security-scan notices, and other boilerplate/status-only events matched by the retained-feedback codebook.
We use this main retained boundary for retained-entry, feedback-actor, body-form, and intent summaries.
Structural pathway analyses keep the broader visible-feedback timeline and state the denominator where results appear.
The filter is content/status based, and agent or bot messages are retained if they contain substantive review, process, evidence, or change-request content.
Two authors independently assessed 100 feedback events and 60 distinct accounts providing first retained feedback. Agreement was 99.0\% (Cohen's $\kappa=0.979$) for feedback retention and 96.7\% ($\kappa=0.951$) for actor classification.
\emph{Strict retained feedback} additionally removes short non-actionable acknowledgments and terminal signals, such as approval-only, thanks-only, LGTM-only, no-comments/no-issues, and merge-ready comments, unless they contain actionable cues such as fix, test, validate, refactor, or failure-related requests.
Across non-raw retained definitions, retained-feedback entry remains a minority of agent-authored PRs.
Relaxed, main, and strict retained boundaries cover 13.3\%, 10.5\%, and 10.3\% of agent-authored PRs, respectively.

\paragraph*{Footprint-score sensitivity}
We recompute footprint strata using tenure-only, contribution-only, and alternative tenure/contribution weights, while keeping each PR's first-human-responder assignment fixed.
PRs whose first human responder lacks scoreable metadata remain outside these footprint-stratified summaries.

\paragraph*{Endpoint censoring sensitivity}
Because open or without-close endpoints may reflect the collection boundary, we repeat integration summaries after excluding PRs opened near the end of the study window and after exclusions that leave one top agent out, so that endpoint patterns are not affected by late-window censoring or a single dominant agent.
Across the main and sensitivity summaries, proportions are reported with counts and denominators, with Wilson or difference intervals for selected actor, syntax, and endpoint contrasts in the artifact.

\section{Results}
\label{results}

\subsection*{RQ1: Entry}
\label{sec:rq1_results}

\begin{figure*}[tb]
  \centering
  \includegraphics[width=0.95\textwidth]{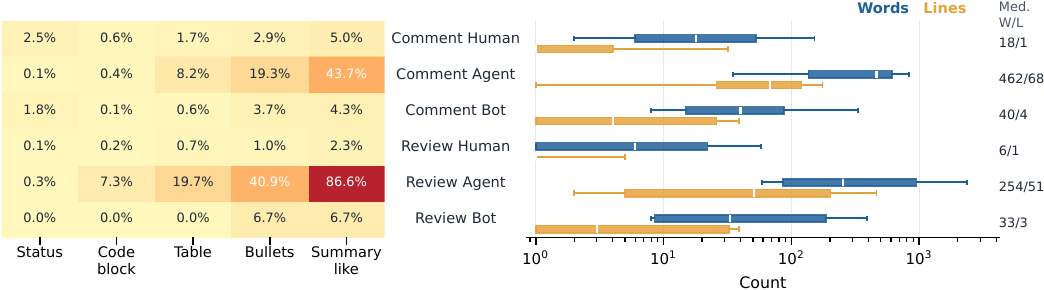}
  \caption{RQ2 feedback body form by channel and actor. Left heatmap cells report the percentage of retained feedback events in each channel-actor group whose body matches each syntax feature. Right boxplots summarize feedback-body word and line counts on a log scale. Boxes show the IQR, whiskers P10--P90, numeric labels mark medians. Outliers hidden. Bot=automation bot.}
  \Description{A two-panel figure with shared group labels in the middle.
  The left side is a heatmap for Comment Human, Comment Agent, Comment Bot, Review Human, Review Agent, and Review Bot across Status, Code block, Table, Bullets, and Summary-like syntax features.
  The strongest cells are summary-like Review Agent feedback at 86.6\%, summary-like Comment Agent feedback at 43.7\%, bullets in Review Agent feedback at 40.9\%, and bullets in Comment Agent feedback at 19.3\%.
  The right side is a horizontal interval plot of word and line counts.
  Human comments have a median of 18 words and 1 line.
  Agent comments have a median of 462 words and 68 lines.
  Human reviews have a median of 6 words and 1 line.
  Agent reviews have a median of 254 words and 51 lines.}
  \label{fig:rq2_feedback_body_syntax}
\end{figure*}

Among 325,523 agent-authored PRs, 86,504 (26.6\%) have raw entry through a non-author comment or review, 34,049 (10.5\%) retain review-relevant feedback after filtering, and 33,502 (10.3\%) contain at least one feedback-response cycle~on the feedback timeline (RQ3).
First retained entry actors are analyzed within the subset containing review-relevant feedback, which is smaller than the raw visible PR-thread record.
Over the common observation interval, raw PR-thread entry occurred in 30.6\% of agent-authored PRs, 33.5\% of human-authored PRs, and 42.2\% of bot-authored PRs.

\paragraph*{First retained entry actor}
In the 34,049 retained-entry PRs, the first retained actor is nearly split between humans (17,037 PRs, 50.0\%, Wilson 95\% CI [49.5, 50.6]) and agents (16,132 PRs, 47.4\%, [46.8, 47.9]), i.e., 5.0\% of all 325,523 agent-authored PRs.
Automation bots account for 856 PRs (2.5\%, [2.4, 2.7]) and unresolved agent/bot accounts for 24 PRs (0.1\%, [0.0, 0.1]).
RQ1's answer is therefore that retained PR-thread feedback occurs for a minority of agent-authored PRs.
When it occurs, the first retained entry actor is almost evenly split between humans and agents.

\paragraph*{First human triager footprint}
Among scoreable first-human triagers, accounts in the largest public GitHub footprint quartile provide the most first retained feedback (Figure~\ref{fig:rq1_human_footprint}).
The score-distribution plot shows the covered account distribution over this continuous score, with quartile cut points at 0.56, 0.73, and 0.86.
Among the 17,037 PRs whose first retained entry came from a human, 9,185 (53.9\%) join to a scoreable engaging account in the footprint table.
The first-human-triager plot displays this scoreable subset.
Q1 accounts provide the first retained human entry for 1,301 PRs (14.2\%), Q2 accounts for 1,540 PRs (16.8\%), Q3 accounts for 2,219 PRs (24.2\%), and Q4 accounts for 4,125 PRs (44.9\%).
The remaining 7,852 first-human PRs (46.1\% of the full first-human denominator) come from accounts whose metadata is unavailable and are therefore not assigned to quartiles.
These no-metadata PRs correspond to 2,809 unique first-human triager accounts that appear in retained feedback but have no match in the user metadata and footprint-score table.
This attrition typically results from standard extraction constraints, such as accounts being deleted, renamed, or suspended by GitHub before profile metadata could be fetched via GraphQL.
The no-metadata stratum denotes uncovered metadata.
Within the 53.9\% of first-human PRs covered by profile metadata, Q4 accounts provide 44.9\% of first retained human feedback.

\begin{figure}[tb]
  \centering
  \includegraphics[width=0.90\columnwidth]{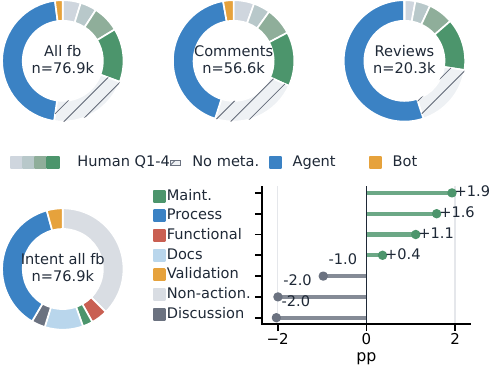}
  \caption{RQ2 event-level feedback actors and intent mix. Maint.=Maintainability, Docs=Documentation, Non-action.=Non-actionable.}
  \Description{A compact multi-panel figure.
  The top row shows donut charts for all retained feedback, comments, and reviews.
  Across all retained feedback, Q1 humans are 5\%, Q2 humans are 4\%, Q3 humans are 7\%, Q4 humans are 14\%, no-metadata humans are 22\%, agents are 46\%, and automation bots are 2\%.
  In comments, agents are 42\%.
  In reviews, agents are 55\%.
  The lower-left panel is a donut chart for 76,936 labeled retained feedback events.
  Non-actionable feedback and Process feedback are each about 37\%, Documentation feedback is about 10\%, and the remaining slices are smaller.
  The lower-right panel is a diverging point-and-line chart of review-minus-comment percentage-point differences, sorted from largest positive difference to largest negative difference.
  Every intent category appears in both comments and reviews.
  The largest channel differences are small, around two percentage points.}
  \label{fig:rq2_feedback_actor_intent}
\end{figure}

\subsection*{RQ2: Feedback}
\label{sec:rq2_results}

\paragraph*{Feedback channels and syntax features}
Figure~\ref{fig:rq2_feedback_body_syntax} summarizes the channel and body-shape side of RQ2.
Of the 77,080 deduplicated retained feedback events, 144 have unresolved actor labels and are excluded from RQ2, leaving 76,936 events.
Most retained feedback appears as PR comments, with 56,589 events (73.6\%).
GitHub review events account for the remaining 20,347 events (26.4\%).
Figure~\ref{fig:rq2_feedback_body_syntax} shows that feedback on agent-authored PRs is mostly thread comment feedback rather than review events.

The body text also differs strongly by actor.
Human feedback is usually short.
Human comments have a median of 18 words and one line, while human reviews have a median of 6 words and one line.
The one-line pattern for human reviews is real in the data because the 75th percentile is still one line, and the 90th percentile is five lines.
Agent feedback is much longer.
Agent comments have a median of 462 words and 68 lines, while agent reviews have a median of 254 words and 51 lines.

The syntax features tell the same story in another way.
Human feedback rarely uses structured markup features such as code blocks, tables, bullets, or summary-like format.
Agent feedback uses these features much more often, notably in review events.
Compared with human reviews, agent reviews are +84.3 pp higher on summary-like form (95\% CI [+83.6, +85.0]) and +39.9 pp higher on bullets ([+39.0, +40.9]); in comments, the summary-like gap is +38.6 pp ([+38.0, +39.3]).
Figure~\ref{fig:rq2_feedback_body_syntax} also shows that comments are the larger feedback channel, and agent feedback is more structured.

\begin{figure}[tb]
  \centering
  \includegraphics[width=0.9\columnwidth]{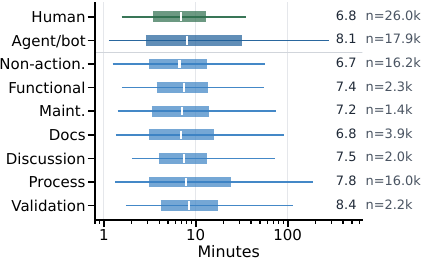}
  \caption{Cycle-level feedback-response latency by actor and intent. Bands show IQR, whiskers P10–P90, and numbers mark medians.}
  \Description{Compact horizontal interval-strip figure.
  The first two rows compare cycle latency for human feedback and Agent/bot feedback.
  The remaining rows pool feedback cycles across actors and compare cycle latency by primary feedback intent.
  Most medians are in the single-digit-minute range, while P90 endpoints extend much farther on the log scale.}
  \label{fig:results_actor_intent_cycle_latency}
\end{figure}

\paragraph*{Feedback actors}
The top row of Figure~\ref{fig:rq2_feedback_actor_intent} answers the actor part of RQ2 across all retained feedback and by channel.
On all retained feedback, agents provide 35,115 events (45.6\%).
Human accounts provide 40,231 events (52.3\%), and automation bots provide 1,590 (2.1\%).
This all-event view differs from RQ1 because it asks who enters first, while RQ2 asks who provides the feedback events that appear after entry.

The actor mix changes by channel.
Agents provide 11,188 of 20,347 reviews (55.0\%) versus 23,927 of 56,589 comments (42.3\%), a +12.7 pp difference between reviews and comments (95\% CI [+11.9, +13.5]).
Automation bots provide 2.8\% of comments but only 0.1\% of reviews.
Figure~\ref{fig:rq2_feedback_actor_intent} shows review events are more agent-heavy than comments.

The human side is not evenly distributed across footprint strata.
Among humans, Q1 provides 3,682 retained feedback events (4.8\% of all retained feedback events), Q2 provides 3,362 events (4.4\%), Q3 provides 5,525 events (7.2\%), and Q4 provides 10,977 events (14.3\%).
Another 16,685 events (21.7\%) come from humans without footprint metadata.
As in RQ1, this no-metadata group denotes accounts that are not able to join the footprint-score table.
Among scoreable human feedback, Q4 accounts provide the largest share (46.6\%).

\paragraph*{Feedback intent}
The bottom row of Figure~\ref{fig:rq2_feedback_actor_intent} summarizes intent labels attached to feedback events.
The overall distribution is concentrated in a few intent types.
Non-actionable feedback accounts for 28,837 events (37.5\%).
Process feedback has 28,683 events (37.3\%).
Documentation feedback is the next largest group with 7,836 events (10.2\%).
The remaining intent groups are smaller than 5\% of all feedback events.
While our heuristic filter removes system boilerplate (e.g., CI logs), the remaining dialogue remains largely administrative. The dominance of `Non-actionable' conversational filler (e.g., `LGTM') and `Process' workflow coordination (e.g., `/approve') suggests that visible human-agent interaction less frequently focuses on actual code correctness.

The comparison between reviews and comments is more stable than the actor and body-shape comparison.
Every intent category appears in both comments and reviews, and their shares are similar.
For reviews, non-actionable and process feedback account for 36.0\% and 38.4\%.
For comments, they account for 38.0\% and 36.9\%.
The largest absolute channel differences are about two percentage points (pp).
Discussion feedback is lower in reviews than in comments, Maintainability feedback is higher in reviews, and Process feedback is slightly higher in reviews.
These differences are much smaller than the actor and syntax differences shown above.
Figures~\ref{fig:rq2_feedback_body_syntax} and~\ref{fig:rq2_feedback_actor_intent} show that retained feedback differs most by channel, actor, and body form.
Intent differences between comments and reviews are smaller.

\begin{figure}[t]
  \centering
  \includegraphics[width=0.9\columnwidth]{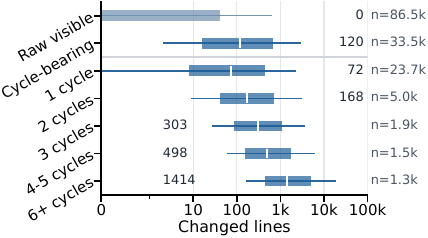}
  \caption{Code-response magnitude after visible feedback. Bands show IQR, whiskers P10--P90, white ticks/numbers mark medians. Outliers are hidden.}
  \Description{Interval-strip figure showing post-feedback changed lines.
  The first rows compare the raw-visible-feedback and cycle-bearing denominators.
  The remaining rows show that changed lines increase as the number of visible feedback-response cycles grows.}
  \label{fig:results_post_feedback_revision}
\end{figure}

\subsection*{RQ3: Feedback-response Cycles}
\label{sec:rq3_results}

\paragraph*{Workflow pathway composition}
Overall, most agent-authored PRs do not enter a feedback-response pathway.
There are 239,019 PRs (73.4\%) with no visible feedback.
Another 44,177 PRs (13.6\%) receive feedback but have no later response-eligible commit.
Combined, these two pathways cover 87.0\%; counting the 8,825 late-feedback PRs without earlier cycles, 89.7\% of agent-authored PRs never enter a feedback-response cycle.
Explicit response cycles are less common.
The single-cycle and multi-cycle pathways contain 16,446 PRs (5.1\%) and 4,682 PRs (1.4\%), respectively.
The remaining 21,199 PRs (6.5\%) end with late feedback after the final code change.
Thus, RQ3 shows that response cycles are uncommon.

\paragraph*{Cycle latency}
The latency table contains 59,159 cycles across 33,502 PRs, comprising 16,446 in the single-cycle pathway, 4,682 in the multi-cycle pathway, and 12,374 in the late-feedback pathway.
The median cycle latency is 7.0 minutes.
Only 54 of 59,159 cycles (0.09\%) have zero latency from same-timestamp ordering, so the 7.0-minute median is not driven by the tie-breaking rule.
The majority of cycles are fast, with 62.1\% occurring within 10 minutes and 88.9\% occurring within 60 minutes.
The distribution is however long-tailed, with P90 at 76.1 minutes and P95 at 483.2 minutes.
The retained-feedback cycle subset is similar at the median.
It contains 31,394 retained cycles across 16,775 PRs with a median latency of 7.1 minutes and P90 of 65.0 minutes.
Figure~\ref{fig:results_actor_intent_cycle_latency} visualizes the skew with compact log-scale interval strips.
Figure~\ref{fig:results_actor_intent_cycle_latency} shows the same median-fast, tail-heavy pattern by actor and intent.

\begin{figure}[t]
  \centering
  \includegraphics[width=0.9\columnwidth]{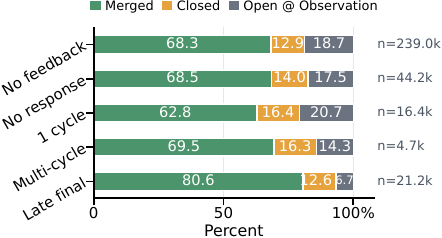}
  \caption{PR-level RQ4 integration endpoint composition by feedback-response pathway.}
  \Description{Stacked horizontal bar chart of integration endpoint percentages by feedback-response pathway.
  No-visible-feedback and feedback-without-code-response PRs merge at about 68\%, single-cycle PRs merge at 62.8\%, multi-cycle PRs merge at 69.5\%, and late-feedback PRs merge at 80.6\%.}
  \label{fig:results_integration_by_pathway}
\end{figure}

\paragraph*{Response}
In the 59,159 agent-authored feedback-response cycles, response commit accounts are often not limited to the PR author.
The largest response-actor category is PR author + others, covering 25,825 cycles (43.7\%).
Mixed non-author response accounts cover another 19,848 cycles (33.6\%).
Non-author human-only response blocks account for 7,955 cycles (13.4\%), while PR-author-only response blocks account for 4,290 cycles (7.3\%).
Non-author agent/bot-only response blocks are rather rare at 1,241 cycles (2.1\%).
The five strata are mutually exclusive.
They are PR-author-only, PR author plus other accounts, non-author human-only, non-author agent/bot-only, and mixed non-author accounts with both human and agent/bot non-author commit accounts.
These categories report commit accounts attached to GitHub commits.

Figure~\ref{fig:results_post_feedback_revision} reports the code-response magnitude after visible feedback.
For PRs with raw visible feedback, changed lines remain sparse (median 0; P90 631; P95 2,074), but the feedback-with-code-response subset is larger at the median and tail (median 120; P90 3,024; P95 8,164).
The cycle-count strata show that repeated cycles are associated with larger response.
One-cycle PRs have a median of 72 post-feedback changed lines, whereas PRs with six or more cycles have one of 1,414 changed lines.
The upper tail also grows with cycle count, from P95 of 6,010 changed lines for one-cycle PRs to P95 of 49,791 changed lines for PRs with six or more cycles.
The outlier check reports changed-lines P95 of 8,164 in the visible-feedback and code-response denominator, 6,440 after dropping the top 1\%, and 3,407 after dropping PRs above 10,000 changed lines.
There is hence a two-level pattern.
Many raw-visible-feedback PRs have no measured post-feedback code response, while cycle-bearing PRs have larger, heavy-tailed post-feedback changes.

\subsection*{RQ4: Integration}
\label{sec:rq4_results}

\paragraph*{Merge outcomes over the entry-cycle composition}
Figure~\ref{fig:results_integration_by_pathway} composes the RQ1 entry and RQ3 feedback-response pathway summaries with integration endpoints.
The unit of analysis is the agent-authored PR, and each is assigned one endpoint category.
The endpoint categories are merged, closed without merging, and open PR.
The pathway-specific endpoint percentages use the same PR-level denominators introduced in RQ3.
These denominators are 239,019 no-visible-feedback PRs, 44,177 feedback-without-code-response PRs, 16,446 single-cycle PRs, 4,682 multi-cycle PRs, and 21,199 late-feedback PRs.
No-visible-feedback PRs are the pathway reference, with a 68.3\% merge rate.
Relative to that reference, feedback-without-code-response PRs are nearly unchanged (+0.1 pp, 95\% CI [-0.3, +0.6]), single-cycle PRs are lower (-5.5 pp, [-6.3, -4.7]), multi-cycle PRs are similar (+1.1 pp, [-0.2, +2.5]), and late-feedback PRs are higher (+12.3 pp, [+11.7, +12.9]); single-cycle PRs also have the largest open PR share (20.7\%).

\paragraph*{Late feedback as an integration signal}
The late-feedback pathway, defined by feedback after the final code change, has the highest observed merge rate (80.6\%). Its 21,199 PRs have zero (8,825 PRs), one (7,265), or two or more (5,109) earlier feedback-response cycles, with merge rates of 79.4\%, 80.8\%, and 82.5\%, respectively. PRs with any earlier cycle (12,374; 58.4\%) merge at 81.5\%, compared with 79.4\% for those with none. Among the zero-cycle PRs, 3,880 have final feedback blocks whose reviews are all approvals.
Among late-feedback PRs, 11,940 have a final feedback block containing only reviews (89.0\% merged). In 8,282 PRs, all reviews in the final feedback block are approvals (93.8\% merged). Of these, 6,873 have review-only blocks and 1,409 have blocks that also contain comments.
Among merged late-feedback PRs, 3,536 record last feedback after the merge timestamp and 9,371 within five minutes before merge, indicating that late feedback often records approval-like or merge-adjacent integration evidence.
The body-form endpoint breakdown is consistent with that interpretation: summary-like first retained bodies are 10.7 pp above the body-form baseline on merged, while short and long plain-text bodies are 4.2 and 3.6 pp below it.
For open PR endpoints, the pattern flips: summary-like first retained bodies are 4.8 pp below the baseline, while short and long plain-text bodies are 2.0 and 1.6 pp above it.

\paragraph*{Integrated interpretation}
\begin{figure}[tb]
  \centering
  \includegraphics[width=0.9\columnwidth]{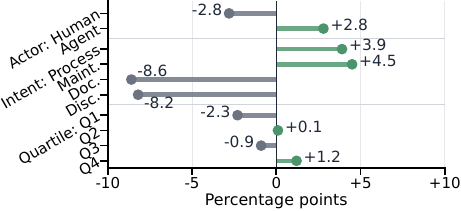}
  \caption{Merged-rate differences (pp) from construct-specific baselines for selected RQ4 strata.}
  \Description{Three compact diverging point-and-line plots of merged-rate differences.
  The actor panel contrasts human and agent first-retained entry, the intent panel contrasts selected feedback intents, and the quartile panel contrasts scoreable first-human-triager footprint strata.}
  \label{fig:results_rq4_endpoint_delta}
\end{figure}

Figure~\ref{fig:results_rq4_endpoint_delta} reports merged-rate differences from construct-specific baselines for selected actor, intent, and first-human footprint-quartile strata.
For first retained actor, the agent row is 2.8 pp above the actor baseline on merged, while the human row is 2.8 pp below it.
For the first retained intent, Process and Maintainability rows are 3.9 and 4.5 pp above the intent baseline on merged, while Documentation and Discussion are 8.6 and 8.2 pp below it.
Footprint-quartile differences on merged are small (-2.3 to +1.2 pp).
For open PR endpoints, the breakdown behind Figure~\ref{fig:results_rq4_endpoint_delta} shows the largest positive contrasts in documentation-first PRs and Q1 first-human triagers: +13.4 pp from the intent baseline and +7.0 pp from the footprint baseline, respectively.
Summary-like first retained bodies are 4.8 pp below the body-form baseline on open PR, and Q4 first-human triagers are 3.9 pp below the footprint baseline.
The Q1 row has the smallest quartile denominator (1,301 PRs).
Together, Figures~\ref{fig:results_integration_by_pathway} and~\ref{fig:results_rq4_endpoint_delta} show that integration endpoints vary with the preceding workflow pathway, so similar merge labels can hide different entry, feedback, and response-cycle states.

\FloatBarrier

\section{Discussion}
\label{discussion}

\subsection{\texorpdfstring{Implications for Studying Human-Agent Collaboration}{Implications for Studying Human-Agent Collaboration}}

Our traces suggest three cautions for studying human-agent coordination in PRs.
First, a merge does not imply visible human oversight: only 10.5\% of agent PRs carry retained feedback, so human engagement should be measured, not assumed.
Second, the first retained feedback often comes from an agent (47.4\% of retained-feedback PRs), and agent feedback is far longer and more structured than human feedback, so studies of review roles and load should separate actors.
Furthermore, such agent-to-agent interactions may raise the risk of automated \textit{echo chambers}. If agents evaluate other agents without human intervention, repositories may become vulnerable to automated rubber-stamping, where automated reviewers approve flawed code due to shared algorithmic blind spots.
Third, approval and merge do not show how much iteration took place, so review depth and trust need sources beyond PR traces, such as interviews or thread reading. For agent developers, these signals extend lifecycle observability~\cite{bergmannAgentDevelopmentLifecycle2026,googleNewSDLCVibeCoding2026} to the repository: which changes receive review-relevant feedback, from whom, and whether commits follow.

While our metrics rely on trace data, these workflow shapes have socio-technical implications for human maintainers. The finding that agent feedback is much longer and more structured than human feedback could point to a cognitive bottleneck. When agents act as first-line triagers, human developers may shift their role from `peer collaborators' to `algorithmic supervisors.' Parsing dense, automated markdown checklists can require a different type of cognitive load than reading a brief, context-rich comment from a human peer. As the volume of agent-authored PRs grows, this asymmetry could add to maintainer fatigue, as humans may need to sift through verbose agent feedback to locate the actual integration blockers.

\subsection{Workflow Metrics for Agent-authored Software Changes}

The pathway results explain why merge should not stand alone.
A merged agent-authored PR may have no visible feedback, feedback without code response, one response cycle, repeated cycles, or late, merge-adjacent feedback.
These states point to different review and verification states, but they now collapse under one endpoint label.
Integration should therefore be read together with the preceding pathway to see whether feedback appeared, whether a code response followed, and whether the final feedback came after the last code change.

\subsection{Threats to Validity and Future Work}
\label{sec:threats_validity}

Following prior agent-authored PR mining work~\cite{popescu2026autonomous, watanabeUseAgenticCoding2026, watanabeHowAICoding2026}, the study identifies agent-authored PRs from public account, branch, and text signals.
This favors precision, which likely varies by signal type, but cannot recover agent-assisted work hidden by private settings, disabled signals, or human accounts.
The same issue may affect the human baseline, and non-repository-matched author groups make cross-group and endpoint contrasts descriptive rather than causal.
Agent PRs in personal repositories may be merged directly by their requester, so missing feedback can reflect repository context.
Similarly, human feedback may come from the developer who directed the agent and is steering it, rather than from an independent reviewer; our actor classes separate humans from agents and bots, but not requesters from reviewers.

The workflow reconstruction captures public PR-thread traces: comments, reviews, commits, endpoints, and timestamps.
It omits private review, local agent iteration, IDE/chat traces, and agent-runtime state, so missing visible feedback does not imply missing review, nor do traces reveal review depth or correctness.
Feedback-response cycles and post-feedback revision are temporal signals, and rebases or force-pushes can rewrite their timestamps; they do not show that commits address or result from the feedback.
Body-form and late-feedback endpoint patterns may also reflect repository automation and review conventions.

The retained-feedback filter and public GitHub footprint score also limit the constructs.
Retained feedback is a conservative review-relevant subset, not a complete measure of all useful feedback.
Footprint strata summarize public trace profiles rather than expertise or quality, and no-metadata accounts remain uncovered.
Furthermore, the 0.58 macro-F1 for intent labeling reflects the challenge of classifying heavily imbalanced data ($\sim$75\% administrative intents); we therefore use these labels strictly as an aggregate descriptive stratum rather than for precise PR-level classification.
Two endpoint robustness checks are stable: pathway endpoint rates are unchanged under the 30-day mature-PR filter, and late-feedback merge rates remain 79.1--81.1\% in top-agent leave-one-out checks.
Late-opened PRs also had less time to receive feedback or commits.
We report intervals and effect sizes rather than significance tests.
The findings are most directly informative for public GitHub repositories during 2025--2026 where agent activity is visibly marked and PR-based development is routine.
Future work can connect these workflows to downstream maintenance signals and richer IDE, chat, CI, and agent-runtime traces.

\section{Related Work}
\label{sec:related_work}

\paragraph*{Coding agents in software development}
As coding tools move from completion and chat toward repository-facing agents~\cite{pengImpactAIDeveloper2023,chenCodeMeMe2025,treudeHowDevelopersInteract2025}, benchmarks still emphasize task completion, accuracy, or issue resolution~\cite{wangSurveyLargeLanguage2024,liangSWEBenchIllusionWhen2025a}.
These studies measure coding capability more than repository uptake after an agent-produced change becomes a PR, while recent work shows that human feedback remains important during agent-assisted planning and code generation~\cite{takerngsaksiriHumanIntheLoopSoftwareDevelopment2025b}.
This study examines the later repository-facing stage after PR creation.

\paragraph*{Pull requests as socio-technical workflows}
Pull requests are socio-technical workflows, not only containers for code changes, and are shaped by technical risk, contributor reputation, project norms, and reviewer workload~\cite{tsayInfluenceSocialTechnical2014,kononenkoStudyingPullRequest2018}.
Prior work links PR latency to contributor familiarity, project load, and PR characteristics~\cite{yuWaitItDeterminants2015}, and shows that review and acceptance outcomes depend on technical and social factors rather than code features alone~\cite{deyEffectTechnicalSocial2020}.
Recent work also studies PRs as coordination structures, including overdue-PR interventions and links between PRs and issues~\cite{maddilaNudgeAcceleratingOverdue2023,desouzaRevealingSoftwareDevelopment2024}.
Mining studies warn that large-scale GitHub analyses inherit missing actions, noisy account labels, and selection bias~\cite{kalliamvakouPromisesPerilsMining2014}; this motivates the construct limits in Section~\ref{sec:threats_validity}.

\paragraph*{Review automation and human-agent feedback}
Modern PR threads contain human review, automation-bot messages, and increasingly agent-mediated review.
Code-review bot research shows that automation can alter pull-request dynamics, developer workflows, and notification burden~\cite{wesselEffectsAdoptingCode2020,wesselQualityGatekeepersInvestigating2022,wesselDontDisturbMe2021}.
Large-scale evidence from review conversations shows that human reviewers provide broader feedback than agents, including understanding, testing, and knowledge transfer, and that adoption differs for AI and human suggestions~\cite{zhongHumanAISynergyAgentic2026}.
This work motivates the actor layer, which separates humans, agents, and automation bots before analyzing response cycles, revision, and integration.

\paragraph*{Empirical studies of agent-authored pull requests}
Recent empirical studies characterize agent-authored PRs,
focusing on acceptance and activity patterns~\cite{watanabeUseAgenticCoding2026,popescu2026autonomous,yoshiokaLetsMakeEvery2026}, code modifications~\cite{ogenrwotHowAICoding2026},
testing [10],
security~\cite{siddiqSecurityAgeAI2026}, rejections~\cite{ehsaniWhereAICodingAgentsFail2026},
and cross-PR references~\cite{khemissiHumansIntegrateAgentsFix2026}.
Prior AIDev analyses~\cite{liAIDevStudyingAICodingAgents2026} relate PR descriptions~\cite{watanabeHowAICoding2026}, collaboration signals~\cite{nachumaWhenAITeammates2026}, and code ownership~\cite{gaoAutopilotEmpiricalStudy2026} to review and merge, with about 80\% of AI-co-authored PRs from non-owners merged without explicit review~\cite{gaoAutopilotEmpiricalStudy2026}. In our corpus, 73.4\% of agent PRs receive no visible feedback. Where these studies aggregate review activity per PR, we ask how review unfolds before merge, treating the thread as a sequence. Read in order, the thread shows who reviews an agent's PR first and whether a merge followed revision or a single approval.

\section{Conclusions}
\label{conclusion}

Agent-authored PR timelines reveal how feedback participation and code revision relate to integration outcomes. Only 26.6\% of 325,523 agent-authored PRs receive any visible feedback, and just 10.5\% carry feedback substantive enough to retain under our main filter. Where retained feedback appears, the first such feedback is nearly split between humans (50.0\%) and agents (47.4\%), so agents give the first retained feedback on about 5.0\% of all agent-authored PRs, a pattern merge rate alone cannot surface.
No-feedback and feedback-without-response PRs together account for 87.0\% of the corpus, while only single-cycle and late-feedback PRs differ in merge rate. A ``merge'' label thus conflates PRs integrated without visible feedback, after approval-like late feedback, or after post-feedback commits. By making entry, retained feedback, response cycles, and integration separately measurable, our framework offers a way to ask not just whether agent contributions are merged but also how.
We encourage future benchmarks evaluating coding agents to adopt these workflow-aware metrics to make the visible cost of human oversight and repository integration measurable.

\newpage
\bibliographystyle{IEEEtran}
\bibliography{references}
\end{document}